\documentclass[conference]{IEEEtran}
\IEEEoverridecommandlockouts 
\usepackage{amsmath,amscd,amssymb,amsgen,amsfonts,amsbsy}
\usepackage{mathrsfs}
\usepackage{amsthm}
\usepackage[utf8x]{inputenc}
\usepackage{color}
\usepackage{textcomp}
\usepackage{float}
\usepackage{latexsym}
\usepackage{graphicx}
\usepackage{tikz}
\usetikzlibrary{arrows.meta,positioning}
\usetikzlibrary{automata,arrows,positioning,calc}
\usepackage{url}
\usepackage{cite}
\usepackage{algorithmic}
\usepackage[ruled,lined]{algorithm2e}
\usepackage{breqn}
\usepackage{booktabs,tabularx,array}
\newcommand{\prob}[1]{\mathsf{Pr}\left( #1 \right)}

\newcommand{\remove}[1]{}

\newcommand{\comments}[1]{}

\newcommand{\bm}[1]{\boldsymbol{#1}}
\usepackage{balance}

\newtheorem{lemma}{Lemma}
\newtheorem{proposition}{Proposition}

\newtheorem{theorem}{Theorem}

\newtheorem{assumption}{Assumption}
\newtheorem{conjecture}{Conjecture}
\usetikzlibrary{shapes.geometric}

\tikzset{
	buffer/.style={
		draw,
		shape border rotate=120,
		isosceles triangle,
		isosceles triangle apex angle=69,
		fill=white,
		node distance=10cm,
		minimum height=10em
	}
}
\balance
\makeatother

\title{Partially Observable Multi-action Restless Multi-Armed Bandits: A Heuristic Approach}
\author{
\begin{tabular}{ccc}
  Rahul Meshram\thanks{A part of this paper was presented at the National Communication Conference (NCC), 2026 \cite{Meshram:NCC25}.} &  Kesav Ram Kaza
    \\
    Dept. of Electrical  Engineering,
      & Dept. of Information Technology, 
   \\
      IIT Madras, Chennai, India.
     &  IIIT Allahabad, Prayagraj, India.  
     \\
     rahulmeshram@ee.iitm.ac.in 
     & 
     krkaza@iiita.ac.in
 \end{tabular}
}

\begin{document}

\maketitle

\begin{abstract}
\textcolor{black}{
Partially observable restless multi-armed bandits  (PO-RMAB) are a class of sequential decision problems with unobservable states and are popular for modeling resource allocation problems in various applications such as multi-channel wireless communication systems, recommendation systems and public-health outreach planning, etc. We consider a finite-state, multi-action (more than two) model of PO-RMAB for multi-channel communication systems. The state is not observable to the decision maker (transmitter) except for observations like ACK/NACK. The different actions denote different power levels of the transmitter, and there is a budget constraint on the total transmit power. The reward depends on state and action. The objective is to maximize the long term discounted cumulative reward under budget constraints. We develop a Lagrangian relaxation based solution and discuss heuristics called the greedy policy and the decoupled rollout policy. We further provide analysis of the Lagrangian relaxed value function and show that the optimal allocation is monotone in action for identical arms. We show that the greedy policy for Lagrangian relaxed value function is optimal. We demonstrate with a numerical study, the performance of the one step greedy policy, decoupled rollout policy and stochastic policy, for identical arms with monotone rewards and non-identical arms with non-monotone rewards. The simulation results show that a simple one step greedy policy performs better than the decoupled rollout and stochastic policies under non-monotone reward structure. 
}
\end{abstract}

\section{Introduction}

In classical wireless communication literature, the problem of multi-channel power allocation under total power constraint has been widely studied. This problem is usually posed as a static optimization problem of maximizing expected sum rate or throughput at an arbitrary time-instant. This formulation makes an i.i.d. assumption across channels and time \cite{tse2005fundamentals, viswanath2001asymptotically, setoodeh2009robust,Berry2002communication}. Later, the problem of power allocation/control was extended to allow the maximization of a general utility function under total power constraints \cite{Georgiadis2006resource, dall2011power}.
The above formulations do not consider the correlated nature of the channel that impacts long term throughput. 
To address this gap, a correlated channel model with a the Markov channel assumption was introduced for packet scheduling in wireless communication by \cite{Karmokar2006optimal}, and it was extended to a hidden Markov channel in \cite{Karmokar2006pomdp}.

Correlated channels have been modeled as  finite-state Markov chains 
(FSMC), \cite{Gilbert60,Goldsmith2002, Wang1995, Zhang1999, Babich2002,Chockalingam1998performance}.
Based on the observability of channel state, there are two ways model these problems--- 

(1) Markov decision process where state is perfectly observable and (2) partially observable Markov decision process where state is not perfectly observable for all actions.  

We study a multi-channel communication system with $N$ independent channels with finite number of states (each channel can be temporally correlated). At each time step, the transmitter can ``interact'' with more than one channel using different power levels, and there is a budget constraint at the transmitter. We study the problem of long term throughput/utility maximization via dynamic power allocation, which is a sequential decision problem. 

In the literature on sequential decision problems, restless multi-armed bandits (RMAB) have been extensively studied for dynamic resource allocation under uncertainty \cite{Whittle88}. In RMAB, there are $N$ independent arms, each arm can be in a set of finite states at any given time, and the state of each arm evolves at each time step based on the action chosen by the decision maker. The objective is to maximize the long term cumulative reward function, subject to a budget constraint at each time step.

In our formulation, each arm corresponds to a channel, and actions correspond to different power levels or modulation schemes used by the transmitter. The reward is throughput/goodput. Higher power levels improve throughput in poor states but increase energy expenditure. Since channel states are not directly observable, and must be inferred from ACK/NACK or noisy feedback, the problem becomes a partially observable restless multi-armed bandit problem with multiple states and actions. 
The restless bandit framework enables efficient scheduling and power control. This approach has potential for near-optimal decisions on channel and power selection under limited observability, with applications in opportunistic communication and internet of things (IoT).

Multi-action partially observable (PO) RMAB model has applications in scheduling problems in  the  age of information.  \cite{Kadota2018scheduling,Hsu2019scheduling,Wang2026partially} have studied two state and two action model for these applications.

\subsection{Related work}

In wireless communication, fading channels have been modeled as finite-state Markov channel (FSMC) in \cite{Goldsmith2002, Wang1995, Babich2002, Zhang1999}. 
An FSMC is a powerful and tractable model for modeling and analysis. This work has been extended to Markov decision models with power control and has been studied for energy harvesting applications, cognitive radio, utility maximization with power and scheduling constraints in multi-hop networks \cite{Georgiadis2006resource}. Further, the popularity FMSC model for wireless fading channels is due to the applicability of theoretical results from Markov decision processes \cite{Karmokar2006optimal, Mu2020power} and reinforcement learning algorithms like Q-learning algorithms \cite{Djonin2007q}. In the MDP based model, the decision maker assumed to have perfect channel state information (CSI). For scenarios with no perfect CSI, FMSC model has been analyzed using a partially observable Markov decision process \cite{Karmokar2006pomdp,Aprem2013}.  

Restless multi-armed bandit problem has been studied for multi-channel communication, and opportunistic scheduling with partial observability under sensing constraints. A two state Gilbert-Eliot channel model was considered in \cite{Ouyang11,Ouyang12,Ouyang14}.
In some of these problems, a myopic sensing policy is optimal under certain transition dynamics \cite{Ouyang12,Ouyang14}. All these models assumed partially observable states. Partially observable RMABs (PO-RMABs) have been applied in domains such as opportunistic communication \cite{Ahmad09,LiuZhao10,kaza2024constrained, kaza2019whittle}, and recommendation systems \cite{Meshram18}. These studies consider two-state, two-action settings (play or not play), where hidden arm states are tracked via Bayesian belief updates and policies are typically analyzed through Whittle-index based approaches.

In PO-RMAB with two action models, the optimality of the myopic policy is studied in \cite{Zhao08} for multi-channel opportunistic model. Later in  \cite{Ouyang14}, multi-state partially observable model with two actions was analyzed for opportunistic communication and optimality of the myopic policy is studied.

Two state PO-RMABs have been studied using Whittle index policy and myopic policy. The Whittle index policy \cite{Whittle88} is popular heuristic solution for RMAB and it is shown to be near optimal. To use this approach, the indexability condition is the key and it requires structural assumption on the model. For two-state, two action PO-RMAB, indexability is analyzed in earlier work \cite{LiuZhao10, Meshram18,kaza2019whittle, nino2026adherence, Aalto2019whittle}.  
Recently, \cite{Akbarzadeh2022indexability} studied a PO-RMAB model under a ``controlled restart'' assumption, established indexability under some structural condition, and presented a Whittle index algorithm. In \cite{Liu2025relaxed}, the authors considered multi-state PO-RMAB restless bandits and claimed indexability when the discount factor is less than $0.5$. They assumed that the state of an arm is known exactly when it is played.


Alternatively, rollout policies for Markov decision processes and reinforcement learning were studied in \cite{Bertsekas20,Bertsekas20b}. A simulation based approach for RMAB when the state is observable was considered in \cite{Meshram2020}. Thereafter, rollout policy is studied as an alternative to Whittle index policy for PO-RMAB with a two-state-two-action model in \cite{kaza2024constrained}. 

The optimal power allocation for multichannel communication system was studied in classical wireless communication literature \cite{tse2005fundamentals}, and water filling algorithm is popular for Additive white Gaussian noise (AWGN) channels, and it has been generalized to MIMO fading channels under various application scenarios \cite{Wang2015waterfilling}. 
More recently, \cite{Narayanan2025}, a greedy (myopic) algorithm has been studied for optimal power allocation with generalized Gaussian channels. However, their formulation do not consider the Markov decision model, and makes i.i.d. channel assumption.

PO-RMAB with multiple states ($>2$) and multiple actions ($>2$) together have not explored for the multi-channel communication problems. Partial obseravability of states implies that the decision maker can not observe the exact state; hence, a belief vector is required for each arm. 
Further, the classical Whittle-index policy is not feasible due to the hardness of the problem. It is difficult to show indexability and obtain an index computation algorithm. The simpler alternatives include a greedy (myopic) approach and a simulation based rollout policy. In this paper, we study this multi-state-multi-action PO-RMAB model.

\subsection{Our Contributions}

Our contributions are as follows. 
We study multi-state multi-action partially observable restless multi-armed bandits (PO-RMAB) for multi channel communication systems. The channel condition is described using finite state Markov processes. We propose a more generic model where the transition probabilities can be different for different actions. 
In this model the state is not observable to decision maker; hence, a belief about the state for each arm is maintained and is updated at end of each time slot based on action and observations. The objective is to maximize the expected discounted cumulative reward, we formulate an optimization problem subject to a budget constraint.  

The problem of multi-action PO-RMAB is computationally hard and indexability is difficult to claim. The  approach is to consider a relaxed problem. Using the Lagrangian relaxation method, the coupled RMAB problem is decoupled into $N$ single armed restless bandits. Each decoupled restless bandit is a POMDP model. We discuss the properties of value function for relaxed single armed bandit POMDP model.  
We study the greedy policy and decoupled rollout policy where we solve the knapsack problem.  
The index based policy is difficult and further computation of Lagrangian bound is hard for finite state multi-action POMDPs. 
Hence, we study the greedy policy and the rollout policy. A discussion on the greedy policy for the knapsack problem is provided. We further develop the  mathematical analysis for Lagrangian decoupled value function and show the sufficiency conditions for the monontonicity of optimal policy in belief space, for a single armed bandit.  For a single armed bandit based on value function, we develop sufficiency conditions where monotone allocation is optimal and further show that the greedy allocation of resource in this method is optimal. Theorem 2 and Theorem 3 are new results. These results are proved for identical arms in PO-RMAB model. 

We provide a simulation study on the performance of the greedy policy, decoupled rollout policy and stochastic policy for identical arms case and non-identical arm case. In identical arms case, monotone reward structure is considered and we observed from simulation study that the greedy policy and rollout policy perform equally good, these are better than stochastic policy. For non-identical arms, two numerical examples are  presented, one where rewards are monotone and another where rewards are non-monotone across arms and in state-action spaces. When rewards have monotone structure, the greedy and rollout policies perform very close to one another, and better than the stochastic policy. While in case of non-monotone reward structure in non-identical arms, the greedy policy performs much better than the rollout policy, while both perform better than the stochastic policy.

The paper is organized as follows. We present the  model description in Section~\ref{sec:model}. We discuss the Lagrangian relaxation approach in \ref{sec:Lagrangian-relaxation},  heuristic policies the greedy policy and rollout policy in \ref{sec:heuristics-policies}, and the analysis of Lagrangian value function for multi-armed bandit in \ref{sec:analysis-greedy}. We present numerical examples in \ref{sec:numerical-examples}
We finally make concluding remarks in \ref{sec:concluding-remark}.

\section{Problem Description}
\label{sec:model}

We consider partially observable restless multi-armed bandits (PO-RMAB) with $N$ arms.  Each arm $n$ is a partially observable Markov decision process for $1 \leq n \leq  N.$  The POMDP of arm $n$ is denoted by $\mathcal{M}_n := \{\mathcal{S}_n, \mathcal{A}_n, \mathcal{P}_n, \mathcal{R}_n, \mathcal{O}_n, \mathcal{Z}_n, \beta\}.$
Each arm has $M$ states with state space $\mathcal{S}_n = \{0,1,\dots,M-1\},$ and $J$ actions with action space $\mathcal{A}_n = \{0,1,\dots,J-1\}.$ The state evolution of each of these arms is independent.
We consider a discrete time model where the states evolve in discrete time steps $t.$ $s_n(t) \in \mathcal{S}_n$ denotes the state of an arm $n$ at time step $t.$ The state evolution is according to a Markov process with the transition probability matrix (TPM) of arm $n$ under action $a$ being $\mathcal{P}_n^{a} = \big[p^a_n(i,j)\big],$
where $p^a_n(i,j)$ denotes the probability of transition from state $i$ to $j$ under action $a.$ At each time step $t,$ the decision maker can not observe the exact state of an arm. Instead, a signal from set $\mathcal{O}_n = \{0,1,\dots,K-1\}$ is observed depending on the state and action taken at time step $t.$ Let $\rho_{k,n}^{i,a}$ be the probability of observing signal $k \in \mathcal{O}_n$ from state $i$ under action $a$ i.e., $\rho_{k,n}^{i,a} = \Pr(o = k \mid s_n = i, A_n = a)$.  We call $Z_n = \big[\rho_{k,n}^{i,a}\big]$ as the observation probability matrix (OPM).  
The decision maker selects an action $a_n(t)$ for arm $n$ at time step $t.$ The reward for arm $n$ is $r(s_n(t),a_n(t))$ with action $a_n(t)$ from state $s_n(t),$ and $\mathcal{R}_n$ denotes the reward matrix. $\beta\in (0,1)$ denotes the discount parameter. The goal of decision maker is to maximize the long term infinite horizon discounted cumulative reward (defined below as a function of state) subject to a budget constraint at each time step. 
The expected discounted cumulative reward is 
\[
V(s) = \max_{\phi} \mathbb{E}_{\phi}\!\left[\sum_{t=0}^{\infty} \sum_{n=1}^{N} \beta^{t}\, r_n(s_n(t),a_n(t))\right],
\]
subject to budget constraint $\sum_{n=1}^{N} a_n(t) \leq B, \quad \forall\, t \geq 0,$
where $B$ denotes the total budget per time step. We consider a policy $\phi: \mathcal{H}_t \to \mathcal{A}_1\times \cdots\times\mathcal{A}_N,$
where $\mathcal{H}_t$ is collection of all possible histories, $H(t):=\{\mathbf{a}(1),\mathbf{o}(1),\dots,\mathbf{a}(t-1),\mathbf{o}(t-1)\}$ up to time $t.$
$\mathbf{a}(t)=\{a_1(t),\dots,a_N(t)\}$ denotes an action vector and $\mathbf{o}(t)=\{o_1(t),\dots,o_N(t)\}$ is an observation vector. As the state vector $s(t):=[s_1(t),\ldots,s_N(t)]^T$ is a sufficient statistic for historical trajectory $H_t$, we shall look for a stationary policy $\phi$ which is independent of $t$.

\subsection{Expected Reward and the Dynamic Program}

As states are unobservable, a belief vector (a probability mass function over the state space) is maintained for each arm. The belief vector for arm $n$ at time $t$ is denoted by $\bm{\omega}_n(t),$ and $\bm{\omega}_n(t) = [\omega_n^1(t),\dots,\omega_n^M(t)]^T,$  $\omega_n^s(t)=\Pr(s_n(t)=s \mid H(t),\bm{\omega}_n(0)),$ $s=1,2,\cdots, M,$ and $\bm{\omega}_n(0)$ initial belief vector for arm $n.$
 The belief  vector has the following property.
\[
\sum_{s=0}^{M-1}\omega_n^s(t)=1, \quad \omega_n^s(t)\geq 0.
\]
$\bm{\omega}_n(t)$ is a point in the simplex of dimension of $M-1.$ Let $\Pi$ denote the probability simplex 
\begin{eqnarray*}
    \Pi := \{ \bm{\omega}_n(t): \sum_{s=0}^{M-1}\omega_n^s(t)=1,  0 \leq \omega_n^s(t)\leq 1 \} .
\end{eqnarray*}
The expected immediate reward for arm $n$ is a function of the belief vector and the action selected, as follows.
\[
R(\bm{\omega}_n(t),a_n(t)) 
= \sum_{s \in \mathcal{S}_n} \omega_n^s(t)\, r(s,a_n(t)).
\]

For the belief state for all arms is denoted by matrix $\Omega :=(\bm{\omega}_1,\dots,\bm{\omega}_N)$, the optimal infinite horizon discounted cumulative reward is  
\[
V(\Omega) = \max_\phi  \mathbb{E}_\phi\!\left[\sum_{t=0}^{\infty}\sum_{n=1}^N \beta^t R(\bm{\omega}_n(t),a_n(t))\right],
\]
subject to budget constraint $\sum_{n=1}^{N} a_n(t) \leq B$ for all $t \geq 0.$ $V$ is called the optimal value function.

The feasible joint action set $\mathcal{A}$ is defined as follows.  
\begin{eqnarray*}
\mathcal{A} = \Big\{ \bm{a}(t)=(a_n(t))_{n=1:N} : a_n(t)\in\mathcal{A}_n,
\sum_{n=1}^N a_n(t)\leq B \Big\}.
\end{eqnarray*}
From \cite{BertsekasV195,Smallwood-Sondik73}, we obtain the dynamic program which the optimal value function satisfies, as follows. 
\begin{eqnarray}
V(\Omega)=\max_{\bm{a}\in\mathcal{A}}
\Bigg[\sum_{n=1}^N R(\bm{\omega}_n,a_n)+\beta
\sum_{\bm{o}\in\mathcal{O}} V(\tau(\Omega,\bm{o},\bm{a}))\, \times \nonumber \\
\Pr(\bm{o}\mid \Omega,\bm{a})\Bigg].
\label{eqn:dynprog}
\end{eqnarray}
Here, 
$\Pr(\bm{o}\mid\Omega,\bm{a})=\prod_{n=1}^N \Pr(o_n\mid \bm{\omega}_n,a_n),$
due the independence of arms. Let $\Omega'=(\bm{\omega}_1',\dots,\bm{\omega}_N'),$ $\bm{\omega}_n'=\tau(\bm{\omega}_n,o_n,a_n)$.
and $\Omega'=\tau(\bm{\omega},\bm{o},\bm{a}).$

\subsection{Belief Update Rule}
\label{sec:belief-update-rule}
At each time step the current belief vectors are updated based on the observation signals. Let $H_n(t)$ denotes the history of actions, observations, and beliefs for arm $n$, $1 \leq n \leq N$.
The overall history is  denoted by $H(t)=\{H_1(t),H_2(t),\dots,H_N(t)\},$
  $H_n(t)=\{a_n(t'),o_n(t'),\bm{\omega}_n(t')\}_{1 \leq t' < t}.$ 
    The belief about state $s$ of arm $n$ at the end of time $t$ can be written as follows.
\[
\omega_n^s(t)=\Pr(s_n(t)=s \mid H_n(t),a_n(t),o_n(t))
\]  
  Note that $\bm{\omega}_n(t)$ is a sufficient statistic \cite{BertsekasV195}, we have   
\[
\omega_n^s(t+1)=\Pr(s_n(t)=s \mid \bm{\omega}_n(t),a_n(t),o_n(t)),
\] 
for $1 \leq n \leq N.$

For $a_n(t) = 0,$ $1 \leq n \leq N,$  the belief update is 
\begin{eqnarray*} 
    \bm{\omega}_n(t+1)  = P_n^a \bm{\omega}_n(t). 
\end{eqnarray*}
due to no interaction with arm $n$ and no observation from arm $n.$

For arm $n$, given action $a_n(t)=a > 0,$ observation $o_n(t)=k$, and previous belief $\bm{\omega}_n(t)$, 
the belief update for state $s_n(t+1)=s$ at time $t+1$ is
\[
   \omega_{n}^s(t+1) = \Pr(s_n(t+1)=s \mid \bm{\omega}_n(t), a_n(t)=a, o_n(t)=k),
\]
which can be expressed as
\begin{align*}
   \omega_{n}^s(t+1) 
        &=\frac{\omega_n^T \mathsf{diag}\{[p^a_n(s,s')]_{s'\in\mathcal{S}}\}\rho^a_{k,n}} {\omega_n^T\rho^a_{k,n}}. 
\end{align*}


Solving the dynamic program \eqref{eqn:dynprog} is cumbersome for large $N$. Hence, we consider a Lagrangian relaxation of problem in the following section.

\section{Lagrangian Relaxation Approach}
\label{sec:Lagrangian-relaxation}

 
In the Lagrangian relaxation of dynamic program,  a budget constraint is relaxed by introducing Lagrange parameter $\lambda$ for budget constraints.
Lagrangian relaxation is a popular approach for constrained optimization and dynamic optimization, \cite{adelman2008relaxations}.
The dynamic program can be written as follows. 


{\footnotesize{
\begin{eqnarray*}
    V^{\lambda}(\Omega) = \max_{\bm{a} \in \mathcal{J}_N} \left\{ \sum_{n=1}^{N} R(\bm{\omega}_n,a_n) + \lambda\left(B - \sum_{n=1}^{N}a_n\right)
    \right. \nonumber \\ \left. 
    + \beta \sum_{\bm{o} \in \mathcal{O}} V^{\lambda}(\tau(\Omega,\bm{o},\bm{a})) \prod_{n=1}^{N} \prob{o_n ~|~\bm{\omega}_n,a_n}
    \right\}  \nonumber \\
    \label{eqn:DP-1}
\end{eqnarray*}
}}
\normalsize{}
Here, $\bm{a} = (a_1,\cdots,a_n,\cdots,a_N),$ $a_n \in \mathcal{J},$ $\mathcal{J} = \{0,1,\cdots, J-1\},$ and $\mathcal{J}_N = \{0,1,2,\cdots, J-1\}^N.$

This Lagrangian relaxation lead to decomposition of coupled value function into $N$ single-armed restless bandits. Thus, 
\begin{lemma}
The value function is given by 
\begin{eqnarray}
   V^{\lambda}(\Omega) = 
   \sum_{n=1}^{N} V_n^{\lambda}(\bm{\omega}_n) + \frac{B \lambda}{1-\beta},
   \label{eqn:DP-2}
\end{eqnarray}   
where, 
\begin{eqnarray}
     V_n^{\lambda}(\bm{\omega_n}) = 
    \max_{a_n \in \{0,1,2, \cdots,J-1\}} \left\{
    R(\bm{\omega}_n,a_n) - \lambda a_n 
      \right. \nonumber \\ \left. 
    + \beta \sum_{o_n \in \mathcal{O}_n}
    V_{n}^{\lambda}(\tau(\bm{\omega}_n,o_n,a_n)) \prob{o_n~| \bm{\omega}_n,a_n}
    \right\}.
    \label{eqn:val-func-lagrangge-SARB}
\end{eqnarray}
\label{lemma:val-fun-decouple}
\end{lemma}
The proof is given in the appendix of \cite{Meshram2025:MultiAction}. 

The Lagrangian based value function provides an upper bound on optimal value function. 

\begin{proposition}
For any $\lambda \geq 0,$ $V^{\lambda}(\Omega) \geq V(\Omega)$ for all $\Omega \in \Pi^N.$ Here, $\Pi$ is a simplex of dimension $M-1$ (belief simplex). $\bm{\omega}_n \in \Pi$ for all $n,$ $\Omega =(\bm{\omega}_1,\cdots,\bm{\omega}_N).$
\label{Prop:Val-fn}
\end{proposition}
The proof can be found in the appendix of \cite{Meshram2025:MultiAction}

The Lagrangian bound can be computed by solving the optimization problem with respect to the Lagrangian variable $\lambda.$ Thus, we have  
\begin{eqnarray}
    \min_{\lambda \geq 0} V^{\lambda}(\bm{\omega}) = 
   \sum_{n=1}^{N} V_n^{\lambda}(\bm{\omega}_n) + \frac{B \lambda}{1-\beta}
   \label{eqn:Val-lagrange-min}
\end{eqnarray}
This optimization is a min-max problem, the minimization is with the dual variable $\lambda \geq 0$ and the maximization is with respect to the primal variables which are the actions of each arm in the value function.


Computation of Lagrangian value function  requires us to solve for the value function $ V_n^{\lambda}(\bm{\omega}_n).$ This is the POMDP parametrized by $\lambda$ for each arm $n,$ it is solved by using value iteration algorithm and is a computationally hard problem. 

Using the point based value iteration algorithm we can approximate the value function for POMDP. The parameter $\lambda$ has to be updated using a sub-gradient or finite difference method. Thus, finding the optimal $\lambda^*$ is very challenging in POMDPs because the dimension of belief is infinite, this increases the computational complexity of the value function. 

\subsection{Single-armed restless bandit: parametrized POMDP}
In the following, we analyse the properties of value function $V^{\lambda}(\bm{\omega}_n)$ as function of belief vector $\bm{\omega}_n$ and parameter $\lambda.$ 

\begin{lemma}
\begin{enumerate}
\item $V_n^{\lambda}(\bm{\omega}_n)$ is piecewise-linear and convex  in $\bm{\omega}_n$ for fixed $\lambda.$
\item 
$V_n^{\lambda}(\bm{\omega}_n) $ is piecewise linear, convex, and  decreasing in $\lambda$ for fixed $\bm{\omega}_n.$ Further, as $\lambda \rightarrow \infty$, we have
\begin{eqnarray}
    \frac{\partial V_n^{\lambda}(\bm{\omega}_n)}{\partial \lambda} \rightarrow 0 .
\end{eqnarray}
\item $V_n^{\lambda}(\bm{\omega}_n)$ is Lipschitz in $\bm{\omega}_n$ with a suitable Lipschitz constant $L_V = \frac{L_1}{1-\beta L_2}.$  Here $L_1$ and $L_2$ are positive and finite quantities.
\end{enumerate}
\label{lemma:Vproperties}
\end{lemma}
The proof is by using the induction principle. This result is  proved in  \cite{Meshram2025:MultiAction}.
The convexity of value function for POMDP in belief vector is well known and was studied in  \cite{Astrom69, Sondik78}. 

Next, we discuss value function in a single armed bandit as function of $\lambda$
We rewrite the value function for arm $n$ under fixed policy $\phi$ as follows.
\begin{eqnarray*}
    V_{n}^{\lambda,\phi}(\bm{\omega}_n) = \widetilde{V}_{n}^{\lambda,\phi}(\bm{\omega}_n)
    - \lambda \widehat{V}_{n}^{\lambda,\phi}(\bm{\omega}_n),
\end{eqnarray*}
where
\begin{eqnarray*}
\widetilde{V}_{n}^{\lambda,\phi}(\bm{\omega}_n)
 =  \mathbb{E}_{\phi}\left[\sum_{t=0}^{\infty} \beta^t R(\bm{\omega}_n(t),a_n(t)) \right],   
\end{eqnarray*}

\begin{eqnarray*}
\widehat{V}_{n}^{\lambda,\phi}(\bm{\omega}_n)
 =  \mathbb{E}_{\phi}\left[\sum_{t=0}^{\infty} \beta^t a_n(t) \right].   
\end{eqnarray*}
Hence, whenever the value function is differentiable in $\lambda,$ we have 
\begin{eqnarray*}
    \frac{\partial   V_{n}^{\lambda,\phi}(\bm{\omega}_n) }{ \partial \lambda} = - \widehat{V}_{n}^{\lambda,\phi}(\bm{\omega}_n).
\end{eqnarray*}
Further, $\widehat{V}_{n}^{\lambda,\phi}(\bm{\omega}_n) > 0$ when $a_n(t)>0. $  Note that 
\begin{eqnarray*}
   V_{n}^{\lambda}(\bm{\omega}_n) = \max_{\phi \in \Phi_{n} }  \left[ \widetilde{V}_{n}^{\lambda,\phi}(\bm{\omega}_n)
    - \lambda \widehat{V}_{n}^{\lambda,\phi}(\bm{\omega}_n)  \right]
\end{eqnarray*}
and the optimal policy set at $(\bm{\omega}_n,\lambda)$
\begin{eqnarray*}
  \Phi^*_{n}(\bm{\omega}_n,\lambda)   = \arg\max_{\phi \in \Phi_{n}} \left[ \widetilde{V}_{n}^{\lambda,\phi}(\bm{\omega}_n)
    - \lambda \widehat{V}_{n}^{\lambda,\phi}(\bm{\omega}_n)  \right].
\end{eqnarray*}

\begin{lemma}
 \begin{enumerate}
     \item $0 \leq \widehat{V}_{n}^{\lambda,\phi}(\bm{\omega}_n) \leq \frac{J-1}{1-\beta}.$
     \item $V_{n}^{\lambda}(\bm{\omega}_n)$ is Lipschitz in $\lambda$ with Lipschitz constant $L_{\lambda} = \frac{J-1}{1-\beta},$ that is, 
     \begin{eqnarray*}
        \vert V_{n}^{\lambda_1}(\bm{\omega}_n) - V_{n}^{\lambda_2}(\bm{\omega}_n) \vert \leq L_{\lambda} | \lambda_1 - \lambda_2|
     \end{eqnarray*}
     \item Given belief $\bm{\omega}_n,$ at the values of $\lambda$ where several policies are simultaneously
optimal, $V_n^\lambda(\bm{\omega}_n)$ need not be differentiable.
The subdifferential with respect to $\lambda$ is
\begin{equation*}
\partial_\lambda V_n^\lambda(\bm{\omega}_n)
=
\operatorname{co}
\left\{
-
\widehat V_n^\phi(\bm{\omega}_n)
:
\phi\in\Phi^*_n(\lambda,\bm{\omega}_n)
\right\},
\end{equation*}
where $\operatorname{co}$ denotes the convex hull.

 \end{enumerate}   
\end{lemma}

The proof is through using mathematical induction; by upper bounding the value function in each step, we obtain the desired result.

Further, $\lambda$ is scalar, the convex hull of a collection of real
numbers is simply the interval between the smallest and largest
numbers. Therefore,
\begin{equation*}
\partial_\lambda V_n^\lambda(\bm{\omega}_n)
=
\left[
-
\max_{\phi\in\Phi^*_n(\lambda,\bm{\omega}_n)}
\widehat V_n^\phi(\bm{\omega}_n),
\;
-
\min_{\phi\in\Phi^*_n(\lambda,\bm{\omega}_n)}
\widehat V_n^\phi(\bm{\omega}_n)
\right].
\end{equation*}

Furthermore, for $N$ armed bandit when value functions are differentiable in $\lambda,$ we can have for $\lambda_l \leq \lambda_{\min} \leq \lambda_u$ 
\begin{eqnarray*}
    -\sum_{n=1}^{N} \frac{\partial V_n^{\lambda}(\bm{\omega}_n)}{\partial \lambda} \leq \frac{B}{1-\beta}.
\end{eqnarray*}

\subsection{Indexability of single-armed restless bandit for binary action}

In the binary-action (two action) case, indexability requires that
the passive set $\mathcal P_n(\lambda)$ of arm $n$  to be monotone in $\lambda,$ where 
\begin{equation*}
\mathcal P_n(\lambda)
:=
\left\{
\bm{\omega}_n\in\Pi:
Q_n^\lambda(\bm{\omega}_n,0)
\geq
Q_n^\lambda(\bm{\omega}_n,1)
\right\}
\end{equation*} 
Thus $\lambda_1<\lambda_2$ implies $\mathcal P_n(\lambda_1)
\subseteq
\mathcal P_n(\lambda_2).$

To establish indexability, one studies the
action advantage $D_n^\lambda(\bm{\omega}_n)
=
Q_n^\lambda(\bm{\omega},1)
-
Q_n^\lambda(\bm{\omega},0)$
and seeks conditions under which $D_n^\lambda(\bm{\omega}_n)$ is
non-increasing in $\lambda$ for every fixed $\bm{\omega}_n$.
Such a single-crossing property implies monotone expansion of the
passive region. For indexability, this is equivalent to showing $\frac{\partial D_n^\lambda(\bm{\omega}_n)}{\partial \lambda} \leq  0.$ This is difficult to prove in general. 

The indexability is obtained for two action finite state PO-RMAB  under very restrictive model assumptions like collapsing bandit \cite{Meshram2026AAAI}, restart bandit, machine replacement model \cite{Akbarzadeh2022indexability, white1979b}. For other models with binary action, it is very difficult to show the indexability.
For multi-action PO-RMAB, the indexability remains an open problem.

\section{Heuristic Policies}
\label{sec:heuristics-policies}

We now study heuristic policies for solving PO-RMAB--- 1) the greedy policy that solves  the knapsack problem and 2) rollout policy.
%
\subsection{Greedy policy}
\label{sec:greedy-policy}
Let the belief matrix be \(\Omega\in\Pi^N\) with size \(M\times N\), $\Omega = (\bm{\omega}_1, \cdots, \bm{\omega}_N),$ $\bm{\omega}_n  \in \Pi,$  $1 \leq n \leq N$ and the reward tensor be \(\mathcal{R}\) with size \(M\times J\times N\). Given the budget constraint \(\sum_{i=1}^N a_i \le B\), the greedy selection solves the knapsack problem:

\begin{equation}
\begin{aligned}
\max_{a_1,\ldots,a_N}\quad & \sum_{n=1}^{N} R(\boldsymbol{\omega}_n,a_n)  \ \ \
\text{ s.t.} \ \  \sum_{n=1}^{N} a_n \le B,\\
& a_n \in \{0,1,\ldots,J\},\ \forall n=1,\ldots,N,
\end{aligned}
\label{opt:greedy}
\end{equation}
where the immediate expected reward for arm \(n\) under action \(a_n\) is
\begin{equation*}
R(\boldsymbol{\omega}_n,a_n)
= \sum_{s_n\in\mathcal{S}_n} \bm{\omega}_n^{s_n}. r_n(s_n,a_n).
\end{equation*}

\begin{algorithm}
\caption{Greedy Algorithm for Multi-action PO-RMAB}
\begin{algorithmic}[1]
\STATE \textbf{Input:} Belief state matrix $\Omega$,  reward matrix $\mathcal{R}$ and total maximum budget $B$
\STATE Initial available budget $B_0= B,$ $k=0$ $I = \emptyset,$ $\mathcal{N} = \{1,2,\cdots,N\}.$
\WHILE{$B_k > 0$ (Budget is positive)} 
    \STATE Compute $R(\boldsymbol{\omega}_n,a_n)$ for $a_n \in \mathcal{A}$ and  $n=1,\cdots,N$  
    \STATE Obtain the action and arm with the highest reward.
    $a_n^* =  \arg\max_{a_n} R(\boldsymbol{\omega}_n,a_n)$ and 
$ n^*=\arg\max_{n} R(\boldsymbol{\omega}_n,a_n)$
    \STATE Selected action and arm $\overline{A} = \{(a_{n^*}^{*}, n^*)\}$
    \IF {$a_{n^*}^{*} \leq B_k$ Within budget} 
     \STATE Add action and arm to set $I = I \cup \{(a_{n^*}^{*},n^*) \}$
     \STATE Remove arm $\mathcal{N} = \mathcal{N} - \{n^*\}$
     \STATE Budget reduction $B_{k+1} = B_k -a_{n^*}^{*}$
     \ELSE  
     \STATE Outside budget ($a_{n^*}^{*} > B_k)$
     \STATE Remove Action from playlist $\mathcal{A}^{\prime} = \mathcal{A}^{\prime} - \{a_{n^*}^{*}\}$
    \ENDIF
    \STATE $k = k+1$ 
\ENDWHILE
\STATE Output Set $I$ (Arms, actions)
\end{algorithmic}
\label{algo:greedy}
\end{algorithm}
For a given belief $\bm{\omega}_n,$ find the action with best immediate reward $a_n^* =  \arg\max_{a_n} R(\boldsymbol{\omega}_n,a_n)$
and the best immediate reward is $R_n^* =  \max_{a_n}R(\boldsymbol{\omega}_n,a_n)$. 
Next, the arm selected is 
$ n^*=\arg\max_{n} R_n^*$ and for this selected arm, the action is $a_{n^*}^*.$
Check the remaining budget, if $a_{n^*}^* < B_t$. Then include this action in the set $F = \{a_{n^*}^* \}$. The remaining budget is $B_{t+1} = B_t-a_{n^*}^*.$
For the remaining arms repeat the procedure. It is described in Algorithm~\ref{algo:greedy}.
The intuition behind this is that we have a matrix of dimension $J \times N,$ and the entries in this matrix are immediate expected rewards for the given belief $\Omega$ for all arms.
We move along the actions for each arm, and find the best action using this reward, and also find the best arm. 
Pick that arm. If this is less than the available budget, select it into the box.
Next, consider other arms $J \times N-1$
Repeat earlier procedure: 
Pick an arm and action, if this action is above the budget.
Reduce matrix dimension to $J-1 \times N-1$. The algorithm repeats this until the available budget becomes zero. 
Thus, the greedy policy is a simple and depends only on immediate expected reward.

In addition, the computational complexity of greedy policy is $O(NJB).$

\subsection{Rollout Policy}
\label{subsec:rollout}

We now discuss rollout policy and it is based on lookahead  approach. 
There are many variants of rollout policies and the computational complexity is dependent on rollout policies that is used. For example \textit{exhaustive rollout policy} which involves solving knapsack problem for each rollout (lookahead) horizon in exhaustive manner, \textit{non-decoupled rollout policy} which solves kanpsack problem at each rollout for picking fewer arms out of $N.$ In \textit{decoupled rollout policy}, arms are decoupled using Lagrangian relaxation, rollout (lookahead) horizon policy is employed for each arm independently, the value estimate is obtained, then the knapsack problem is solved. 

The computational complexity of  exhaustive rollout policy scales exponential in number of arms $N$ and it is $O(J^NLH).$ In non-decoupled rollout policy, the computational complexity is lower than exhaustive rollout but it is polynomial in number of arms allowed to play $N^{\prime}$ in each steps, i.e. $O(J^{N^{\prime}}LH).$   Because of this, we study decoupled rollout policy.

\subsubsection{Decoupled Rollout Policy}
We consider  $N$ rollout policies for $N$ arms and compute the approximation to value function using rollout policy. 
This estimated value  is dependent on parameter $\lambda,$ where we assumed that $\lambda$ is fixed. 
This is  used for arm and action selection by solving the knapsack problem. 

The Monte Carlo rollout policy is described as follows. It is a simulation based approach. An approximation of  $Q_n(\bm{\omega}_n,a_n),$  for $\bm{\omega}_n \in \Pi,$  $a_n \in \mathcal{A}$ and $n=1,2,\cdots,N$ is obtained.  
Let $\widetilde{Q}_{n,H,l}^{\phi,\lambda}(\bm{\omega}_n, a_n)$ be value estimate with rollout policy.
There are $L$ trajectories, and each trajectory starts with initial belief vector $\bm{\omega}_n,$ action $a \in \mathcal{A}$ for each $n.$ We run each trajectory for $H$ horizon length.
In each trajectory, we employ a policy $\phi$ and the information obtained over  $l^{\mathsf{th}}$ trajectory is given by 
\begin{eqnarray*}
\left\{ (\bm{\omega}_{n,1,l},a_{n,1,l}, o_{n,1,l},r_{n,1,l}), 
\right. \\ \left.
(\bm{\omega}_{n,2,l}, a_{n,2,l},o_{n,2,l}, r_{n,2,l}), 
\cdots, 
\right. \\ \left.
(\bm{\omega}_{n,H,l}, a_{n,H,l}, o_{n,H,l}, r_{n,H,l}) \right\}
\end{eqnarray*}

The value estimate from $l^{\mathsf{th}}$ trajectory for $\bm{\omega}_n,$  $a_n \in \mathcal{A}$ for $n^{\mathsf{th}}$ arm is 
{\small{
\begin{eqnarray*}
	Q_{n,H,l}^{\phi,\lambda}(\omega, a) = \sum_{h=1}^{H} \beta^{h-1} r_{n,h,l}^{\phi,\lambda} 
	= \sum_{h=1}^{H} \beta^{h-1} R(\omega_{n,h,l},a_{n,h,l}).
\end{eqnarray*} 
}}
Thus, over $L$ trajectories value estimate is 
{ \small{
\begin{eqnarray*}
	\widetilde{Q}_{n,H,L}^{\phi,\lambda}(\omega, a ) = \frac{1}{L}\sum_{l=1}^{L}  Q_{n,H,l}^{\phi,\lambda}(\bm{\omega}_n, a_n).
\end{eqnarray*} 
}}

Next, the knapsack problem is solved:
\begin{equation}
\begin{aligned}
\max\quad & \sum_{n=1}^{N} \widetilde{Q}_{n,H,L}^{\phi,\lambda}(\bm{\omega}_n, a_n) \ \ \ 
\text{   s.t. } \sum_{n=1}^{N} a_n \le B,\\
& a_n \in \{0,1,\ldots,J\},\ \forall n=1,\ldots,N.
\end{aligned}
\label{opt:greedy-rollout}
\end{equation}

The solution of the knapsack problem is obtained using greedy policy.
Belief vector update requires $O(M^3)$ computations.
The rollout policy's worse case complexity is $ O(JHL).$ 
Total computational complexity of decoupled rollout policy for $N$ arms is $O(NJHL).$ 
This policy is computationally less expensive and it is due to decoupling of arms.

\section{Analysis of Lagrangian Decoupled Value Function}
\label{sec:analysis-greedy}

We analyze the optimality of value function in Section~\ref{eqn:val-func-lagrangge-SARB} for restless bandit under the structural assumptions on the model. We first derive the properties of the POMDP problem.  We analyze the monotone allocation rule for identical arms. This is provided in Theorem~$1$, and does not directly imply optimality of the greedy policy. We next analyze the optimality of the greedy allocation rule. This is studied in Theorem $2.$

The monotone likelihood ratio (MLR) order ($\geq_{r}$) is used to compare two belief states.  We also require condition on transition probability matrix. Hence, we assume that the transition probability matrix is totally positive order $2,$ denoted by $\mathrm{TP}_2.$  It is defined in \cite[Section $1$]{Lovejoy87}, 
The belief state $\bm{\omega}_n$ is a probability vector and two belief vectors can be compared using MLR order. 

Suppose a positive correlated channel model, an increasing reward with state, and a structure on the observation probabilities, one can show that the value function for each arm $n$ is monotone in the belief state. 
From \cite{Lovejoy87}, we have the following result.  From Eqn.~\eqref{eqn:val-func-lagrangge-SARB}, we have  
\begin{eqnarray*}
    Q_n^{\lambda}(\bm{\omega}_n,a_n) =  R(\bm{\omega}_n,a_n) - \lambda a_n 
    + \beta \\ 
    \sum_{o_n \in \mathcal{O}_n}
    V_{n}^{\lambda}(\tau(\bm{\omega}_n,o_n,a_n)) \prob{o_n~| \bm{\omega}_n,a_n},
\end{eqnarray*}
and $V_n^{\lambda}(\bm{\omega}_n) = \max_{a_n \in \mathcal{A}_n} Q_n^{\lambda}(\bm{\omega}_n,a_n)$
\begin{assumption}
For each arm $n:$ 
  \begin{enumerate}
      \item $r(s_n,a_n)$ is non decreasing is $s_n$ for each $a_n,$
      \item $r(s_n,a_n)$ is non decreasing in $a_n$ for each $s_n,$
      \item $P^{a_n}$ is $\mathrm{TP}_2$ for each $a_n,$ and arm $n.$
      \item $Z_n^{a}(j) \geq_{r} Z_{n}^{a}(j^{\prime})$ for $j \geq j^{\prime}.$ (observation probability vector ordering for each arm)
  \end{enumerate} 
\label{assumption-1}
\end{assumption}  
\begin{lemma}
 Under Assumption \ref{assumption-1},
  for each arm $n,$ $\bm{\omega}_n \geq_{r} \bm{\omega}_n^{\prime},$ then the optimal value function $V_n^{\lambda}(\bm{\omega}_n)$ is monotone in $\bm{\omega}_n,$ i.e., $ V_n^{\lambda}(\bm{\omega}_n) \geq  V_n^{\lambda}(\bm{\omega}_n^{\prime}).$
\end{lemma}

The lemma suggests that there is preservation of order in value functions as belief states are ordered. 
The proof is along lines of \cite[Proposition $1$]{Lovejoy87}. We omit the proof here.

We now define $\Delta Q_n^{\lambda}(\bm{\omega}_n) := Q_n^{\lambda}(\bm{\omega}_n,a_n) - Q_n^{\lambda}(\bm{\omega}_n,a_n^{\prime}).$ Next we show that $a^*_n: \Pi \rightarrow \mathcal{A}_n$ is an optimal action and it is non-decreasing belief state. Assumption in Lemma $4$ are not sufficient for monotonicity of optimal action in belief state. 

\begin{assumption}
\begin{enumerate}
\item For arm $n,$ $r_n(s_n,a_n)-r_n(s_n,a_n^{\prime})$ is non-decreasing in $s_n$ for every $a_n > a_n^{\prime}.$
\item For each arm $n,$ $P^{a_n}$ and $Z^a_n$ are independent of action.
\end{enumerate}
  \label{assumption-2}
\end{assumption}
%

\begin{lemma}
   Under Assumption~\ref{assumption-1} and \ref{assumption-2}, the optimal action $a_n^*: \Pi \rightarrow \mathcal{A}_n$ non-decreasing on belief space $\Pi$.
\end{lemma}
\begin{proof}
We want to show that $Q_n(\bm{\omega}_n, a_n) - Q_n(\bm{\omega}_n, a_n^{\prime})$ is monotone in $\bm{\omega}_n.$ 
 It implies that 
\begin{eqnarray*}
    \Delta Q_n^{\lambda}(\bm{\omega}_n) = 
    \sum_{s_n} \bm{\omega}_n^{s_n} (r(s_n,a_n) - r(s_n,a_n^{\prime}))   \\ 
   - \lambda( a_n- a_n^{\prime}) + \beta \sum_{o \in \mathcal{O}} 
     \left[V_{n}(\tau(\bm{\omega}_n,o_n,a_n)) \prob{o_n~| \bm{\omega}_n,a_n} \right. \\ \left.  
     - V_{n}(\tau(\bm{\omega}_n,o_n,a_n^{\prime})) \prob{o_n~| \bm{\omega}_n,a_n^{\prime}}\right]. 
\end{eqnarray*}
By our assumption on $P^{a_n}$ and $Z^a_n$ being independent of action, we have 
\begin{eqnarray*}
    \Delta Q_n^{\lambda}(\bm{\omega}_n)  = 
    \sum_{s_n} \bm{\omega}_n^{s_n} (r(s_n,a_n) -  r(s_n,a_n^{\prime})) - \lambda( a_n- a_n^{\prime}).
\end{eqnarray*}
Suppose $\bm{\omega}_n, \bm{\omega}_n^{\prime} \in \Pi,$ and $\bm{\omega}_n \geq_{r} \bm{\omega}_n^{\prime}.$
Then, 
\begin{eqnarray*}
      \Delta Q_n^{\lambda}(\bm{\omega}_n) - \Delta Q_n^{\lambda}(\bm{\omega}_n^{\prime}) = \sum_{s_n} (\bm{\omega}_n^{s_n}- \bm{\omega}_n^{\prime,s_n}) \times \\ (r(s_n,a_n) -  r(s_n,a_n^{\prime})).
\end{eqnarray*}
By assumption~\ref{assumption-2} on reward, we have 
\begin{eqnarray*}
   \Delta Q_n^{\lambda}(\bm{\omega}_n) - \Delta Q_n^{\lambda}(\bm{\omega}_n^{\prime}) \geq 0. 
\end{eqnarray*}
Hence
  $Q_n(\bm{\omega}_n, a_n) - Q_n(\bm{\omega}_n, a_n^{\prime})$ is non-decreasing  in belief $\bm{\omega}.$ Hence optimal action $a_n^*(\bm{\omega}_n)$ is monotone in belief state $\bm{\omega}_n.$  
\end{proof} 

\subsection{Monotone Allocation for Identical Arms}
\label{subsec:monotone-allocation}

We now study the structure of the optimal action allocation when
all arms are identical and provide result  on the existence of optimal allocation as  monotone  rule. The proof is using interchange of pairwise action argument.

For clarity sake we remove the dependence of value functions and belief on $n.$ 
For any two belief states $\bm{\omega},\bm{\omega}^{\prime} \in \Pi$ and
actions $a,a'\in\mathcal{A}$, suppose that the single-arm
action-value function satisfies the increasing-differences
property
\begin{equation}
\begin{split}
&Q^\lambda(\bm{\omega},a)
-Q^\lambda(\bm{\omega},a')
\\
&\qquad \geq
Q^\lambda(\bm{\omega}',a)
-Q^\lambda(\bm{\omega}',a'),
\end{split}
\label{eq:Q-increasing-differences}
\end{equation}
whenever
\[
    \bm{\omega}\geq_r\bm{\omega}'
    \qquad\text{and}\qquad
    a\geq a'.
\]
Here, $\geq_r$ denotes the monotone likelihood ratio (MLR)
ordering of belief states.
The following lemma establishes the monotone structure of an
optimal action allocation.

\begin{theorem}[Existence of Monotone allocation]
\label{lem:monotone-allocation}
Suppose that 
\begin{equation}
    \bm{\omega}_1
    \geq_r \bm{\omega}_2
    \geq_r \cdots
    \geq_r \bm{\omega}_N.
\label{eq:belief-order}
\end{equation}
Suppose further that the single-arm action-value function
$Q^\lambda(\bm{\omega},a)$ satisfies the
increasing-differences property in
\eqref{eq:Q-increasing-differences}.
Consider the resource-constrained action-allocation problem
\begin{equation}
\max_{\bm{a}}
    \sum_{n=1}^{N}
    Q^\lambda(\bm{\omega}_n,a_n)
\label{eq:allocation-problem}
\end{equation}
subject to
\begin{equation}
    \sum_{n=1}^{N} a_n \leq B,
    \qquad
    a_n\in\mathcal{A}.
\label{eq:budget-constraint}
\end{equation}
Then there exists an optimal action allocation $\bm{a}^*
    =
    (a_1^*,a_2^*,\ldots,a_N^*)$
such that $a_1^*
    \geq a_2^*
    \geq \cdots
    \geq a_N^*.$
    
\end{theorem}

\begin{proof}
Let $\bm{a}
    =
    (a_1,a_2,\ldots,a_N)$
be an optimal feasible allocation for
\eqref{eq:allocation-problem}--\eqref{eq:budget-constraint}.
Suppose that this allocation is not monotone with respect to the
ordering of the belief states in \eqref{eq:belief-order}.
Then there exist two arms $i$ and $j$, with $i<j$, such that $ \bm{\omega}_i\geq_r\bm{\omega}_j,$ but $  a_i<a_j.$
Thus, the arm with the smaller belief state is assigned the
larger action. Let $a=a_j,
    a'=a_i.$
Then $a>a'$. Since $Q^\lambda$ has increasing differences,
\eqref{eq:Q-increasing-differences} gives
\begin{equation}
\begin{split}
&Q^\lambda(\bm{\omega}_i,a_j)
-Q^\lambda(\bm{\omega}_i,a_i)
\\
&\qquad\geq
Q^\lambda(\bm{\omega}_j,a_j)
-Q^\lambda(\bm{\omega}_j,a_i).
\end{split}
\label{eq:exchange-increasing-difference}
\end{equation}
Rearranging \eqref{eq:exchange-increasing-difference}, we obtain
\begin{equation}
\begin{split}
&Q^\lambda(\bm{\omega}_i,a_j)
+Q^\lambda(\bm{\omega}_j,a_i)
\\
&\qquad\geq
Q^\lambda(\bm{\omega}_i,a_i)
+Q^\lambda(\bm{\omega}_j,a_j).
\end{split}
\label{eq:exchange-inequality}
\end{equation}


Let us consider a new allocation
$\widetilde{\bm{a}}$ by interchanging the actions assigned to
arms $i$ and $j$: $\widetilde{a}_i=a_j,$ $\widetilde{a}_j=a_i,$ while $ \widetilde{a}_k=a_k,$ for $ k\neq i,j.$ Further note that we have $\sum_{n=1}^{N}a_n = \sum_{n=1}^N \widetilde{\bm{a}}_n.$ The exchanging
the actions does not change the total resource consumption. Consequently, $\sum_{n=1}^{N}\widetilde{\bm{a}}_n
    =
    \sum_{n=1}^{N}a_n
    \leq B,$
Therefore, $\widetilde{\bm{a}}$ is also feasible.
 
We obtain 
\begin{align}
&\sum_{n=1}^{N}
Q^\lambda(\bm{\omega}_n,\widetilde{a}_n)
-
\sum_{n=1}^{N}
Q^\lambda(\bm{\omega}_n,a_n)
\nonumber\\
&=
Q^\lambda(\bm{\omega}_i,a_j)
+
Q^\lambda(\bm{\omega}_j,a_i)
\nonumber\\
&\quad
-
Q^\lambda(\bm{\omega}_i,a_i)
-
Q^\lambda(\bm{\omega}_j,a_j)
\nonumber\\
&\geq 0.
\label{eq:exchange-improvement}
\end{align}

This suggests that the new allocation $\widetilde{\bm{a}}$ is also optimal. 

We can repeatedly apply this pairwise interchange argument to
every pair of arms satisfying $i<j,$ and $a_i<a_j.$
Since both the number of arms and the action space are finite,
after finitely many such interchanges all action inversions are
eliminated. The resulting allocation remains feasible and
optimal and satisfies $ a_1^*
    \geq a_2^*
    \geq\cdots
    \geq a_N^*.$

Hence, there exists an optimal allocation in which an arm with
a higher belief state in the MLR order is assigned a weakly
higher action. Therefore, $\bm{\omega}_i\geq_r\bm{\omega}_j$ implies $a_i^*\geq a_j^*.$
This completes the proof.
\end{proof}

\subsection{Optimality of the Greedy Allocation for Identical Arms  With Value Function}
\label{sec:greedy-optimality}

We now provide sufficient conditions under which the monotone
allocation structure  leads to an optimal greedy resource-allocation policy. 


For an arm with belief state $\bm{\omega}$, define the marginal
gain associated with increasing its action from $k-1$ to $k$ as
\begin{equation}
    G_k(\bm{\omega})
    =
    Q^\lambda(\bm{\omega},k)
    -
    Q^\lambda(\bm{\omega},k-1),
    \qquad k=1,\ldots,J-1.
\label{eq:greedy-marginal-gain}
\end{equation}


\begin{assumption}
\label{ass:greedy-marginal}
For every belief state $\bm{\omega}$ and every
$k=1,\ldots,J-1$, the following conditions hold.
\begin{enumerate}

\item For  $\bm{\omega}\geq_r\bm{\omega}'$ we have  $G_k(\bm{\omega})
    \geq
    G_k(\bm{\omega}').$  
    This assumption follows from increasing difference property.
    
    
\item  Discrete concavity in action: Suppose $r(s,k)-r(s,k-1) \geq r(s,k+1)-r(s,k).$ 

This implies that the marginal gains satisfy the diminishing-returns
property
\begin{equation}
    G_1(\bm{\omega})
    \geq
    G_2(\bm{\omega})
    \geq\cdots\geq
    G_{J-1}(\bm{\omega}).
\label{eq:diminishing-returns}
\end{equation}

\end{enumerate}
\end{assumption}

We next establish the optimality of a greedy resource-allocation
rule.

\begin{theorem}[Optimality of the greedy allocation]
\label{thm:greedy-optimality}
 Suppose for $N$ arms $\bm{\omega}_1
    \geq_r
    \bm{\omega}_2
    \geq_r
    \cdots
    \geq_r
    \bm{\omega}_N.$
    
Suppose that Assumption~\ref{ass:greedy-marginal} holds.
For $N$ armed restless bandits with identical arms, 
then an optimal solution 
is obtained by the following greedy allocation rule:
\begin{enumerate}
\item Starting from $a_n=0$ for all $n$, at each step allocate one
additional unit of resource to an arm $n$ having the largest
currently available marginal gain 
\begin{equation}
    G_{a_n+1}(\bm{\omega}_n)
    =
    Q^\lambda(\bm{\omega}_n,a_n+1)
    -
    Q^\lambda(\bm{\omega}_n,a_n),
\label{eq:greedy-selection-rule}
\end{equation}
provided that $a_n< J-1.$
\item  The procedure is continued until either
the budget is exhausted or all remaining feasible marginal
gains are non-positive.
\end{enumerate}
Furthermore, there exists an optimal greedy allocation
$\bm{a}^*=(a_1^*,\ldots,a_N^*)$ satisfying $ a_1^*
    \geq
    a_2^*
    \geq\cdots\geq
    a_N^*.$
\end{theorem}


\begin{proof}
\textbf{Step 1:  $Q^\lambda(\bm{\omega}_n,a_n)$ in terms of marginal gain}:
For each arm $n$, the action-value function can be written in
terms of its successive marginal gains as

{
\small{
\begin{equation}
\begin{split}
    Q^\lambda(\bm{\omega}_n,a_n)
    &=
    Q^\lambda(\bm{\omega}_n,0)
    +
    \sum_{k=1}^{a_n}
    \left[
    Q^\lambda(\bm{\omega}_n,k)
    -
    Q^\lambda(\bm{\omega}_n,k-1)
    \right]
    \\
    &=
    Q^\lambda(\bm{\omega}_n,0)
    +
    \sum_{k=1}^{a_n}
    G_k(\bm{\omega}_n).
\end{split}
\label{eq:Q-telescoping}
\end{equation}
}}

Summing \eqref{eq:Q-telescoping} over all arms yields
\begin{equation}
\begin{split}
\sum_{n=1}^{N}Q^\lambda(\bm{\omega}_n,a_n)
&=
\sum_{n=1}^{N}Q^\lambda(\bm{\omega}_n,0)
\\
&\quad+
\sum_{n=1}^{N}
\sum_{k=1}^{a_n}
G_k(\bm{\omega}_n).
\end{split}
\label{eq:Q-marginal-decomposition}
\end{equation}

The first term on the right-hand side of
\eqref{eq:Q-marginal-decomposition} is independent of the action
allocation. Hence, maximizing
left hand side is equivalent to maximizing
\begin{equation}
    \sum_{n=1}^{N}
    \sum_{k=1}^{a_n}
    G_k(\bm{\omega}_n)
\label{eq:marginal-objective}
\end{equation}
subject to the budget constraint
\[
    \sum_{n=1}^{N}a_n\leq B.
\]


\textbf{Step 2: Marginal gains and greedy policy:}  
For each arm $n$, consider its sequence of marginal gains
\begin{equation}
    G_1(\bm{\omega}_n),
    G_2(\bm{\omega}_n),
    \ldots,
    G_{J-1}(\bm{\omega}_n).
\label{eq:marginal-sequence}
\end{equation}
By the diminishing-returns condition
\eqref{eq:diminishing-returns}, we have 
\[
    G_1(\bm{\omega}_n)
    \geq
    G_2(\bm{\omega}_n)
    \geq\cdots\geq
    G_{J-1}(\bm{\omega}_n).
\]


Consider all possible marginal increments
\begin{equation}
    \mathcal{G}
    =
    \left\{
    G_k(\bm{\omega}_n):
    n=1,\ldots,N,\;
    k=1,\ldots,A
    \right\}.
\label{eq:all-marginal-gains}
\end{equation}

Suppose that the greedy algorithm has currently assigned action
$a_n$ to arm $n$. Its next feasible increment is $ G_{a_n+1}(\bm{\omega}_n).$
For any $k>a_n+1$, the diminishing-returns property gives $G_{a_n+1}(\bm{\omega}_n)
    \geq
    G_k(\bm{\omega}_n).$
Thus, no unavailable later increment of arm $n$ can have a
larger value than its currently available increment.

It follows that selecting, at every iteration, the largest
currently feasible marginal gain selects the largest admissible
marginal increments while respecting the precedence constraints
within each arm.

\textbf{Step 3: Optimality of greedy policy}:
We can formalize this by an exchange argument. Suppose that
$\bm{a}^{G}$ is the allocation generated by the greedy
algorithm, and let $\bm{a}$ be any other feasible allocation.
Assume that both allocations use $m$ units of resource.


If $\bm{a}$ differs from $\bm{a}^{G}$, let $\ell$ be the first
greedy-selected increment that is not selected by $\bm{a}$.
Since $\bm{a}$ uses the same number of resource units, it must
contain some marginal increment not selected among the first
$\ell$ greedy increments. By construction of the greedy rule,
the value of this alternative increment cannot exceed
marginal increment with greedy policy.
Repeating this exchange procedure transforms any feasible
allocation  into the greedy allocation without
decreasing its total marginal value. Then 
\begin{equation}
    \sum_{n=1}^{N}
    \sum_{k=1}^{a_n^G}
    G_k(\bm{\omega}_n)
    \geq
    \sum_{n=1}^{N}
    \sum_{k=1}^{a_n}
    G_k(\bm{\omega}_n).
\label{eq:greedy-marginal-dominance}
\end{equation}
Using \eqref{eq:Q-marginal-decomposition}, we obtain
\begin{equation}
    \sum_{n=1}^{N}
    Q^\lambda(\bm{\omega}_n,a_n^G)
    \geq
    \sum_{n=1}^{N}
    Q^\lambda(\bm{\omega}_n,a_n).
\label{eq:greedy-Q-dominance}
\end{equation}

Hence the greedy allocation is optimal among all feasible
allocations using the same number of resource units.

\textbf{Step 4: Optimality of greedy allocation}:
If the largest remaining feasible marginal gain is positive,
allocating one additional resource unit strictly increases the
objective. Thus, the greedy algorithm continues until the
budget is exhausted. If the largest remaining feasible marginal
gain is non-positive, then no further resource allocation can
increase the objective, and it is optimal to stop. This proves
the optimality of the greedy allocation under the inequality
constraint.

\textbf{Step 5: Monotone ordering}  
It remains to establish the monotone ordering of the resulting
actions. By Condition-$1$ in Assumption 3, if
$\bm{\omega}_i\geq_r\bm{\omega}_j,$
then $G_k(\bm{\omega}_i)
    \geq
    G_k(\bm{\omega}_j),
    \qquad k=1,\ldots,J-1.$ 

Suppose that an optimal greedy allocation satisfies
$a_i^*<a_j^*$ for some pair satisfying
$\bm{\omega}_i\geq_r\bm{\omega}_j$. Since arm $j$ receives at
least $a_i^*+1$ action increments, the marginal increment $G_{a_i^*+1}(\bm{\omega}_j)$  
has been selected. However, $G_{a_i^*+1}(\bm{\omega}_i)
    \geq
    G_{a_i^*+1}(\bm{\omega}_j).$ 
Therefore, the corresponding increment of arm $i$ is at least
as valuable. By breaking ties in favor of the arm with the
higher MLR-ordered belief, an optimal greedy allocation can be
chosen such that $a_i^*\geq a_j^*.$
Since $\bm{\omega}_1
    \geq_r\bm{\omega}_2
    \geq_r\cdots
    \geq_r\bm{\omega}_N,$
we obtain $a_1^*
    \geq a_2^*
    \geq\cdots
    \geq a_N^*.$ 
This completes the proof.
\end{proof}

\begin{conjecture}
\begin{enumerate}
    \item  We have used assumption $3$ with diminishing marginal returns to prove the optimal policy to be greedy allocation. From our simulation examples,  we believe  this assumption is not required. We conjecture that the greedy allocation is optimal without assumption $3,$ diminishing marginal gain condition. 

    \item We conjecture that the optimal policy is the greedy allocation rule, even if $P^{a_n}$ and $Z^a_n$ are action dependent.
\end{enumerate}
\end{conjecture}

\section{Numerical Examples}
\label{sec:numerical-examples}
In this section, we present simulation results. 
The following three policies are compared and compute the expected discounted cumulative reward over a $T$ horizon.
\begin{enumerate}
    \item \textbf{Greedy policy:} It computes action levels of the arms in each time slot by running Algorithm~\ref{algo:greedy}.
    \item \textbf{Decoupled rollout policy:} In each time slot, it estimates the value of a given action level for an arm by simulating $L$ trajectories of length $H$ (see Section~\ref{subsec:rollout}). Along the simulated (rolled-out) trajectories, greedy policy is used.
    \item \textbf{Stochastic policy:} It is like the greedy policy, except that, it probabilistically chooses action levels for arms according to the weights of the expected rewards, after the action levels for all arms are computed by Algorithm~\ref{algo:greedy}.
\end{enumerate}

We present simulation results for identical and non-identical arms.

\subsection{Examples: Identical arms and monotone reward structure}

\begin{figure}
    \centering
    \begin{tabular}{lr}
    \centering
    \includegraphics[width=0.8\linewidth]{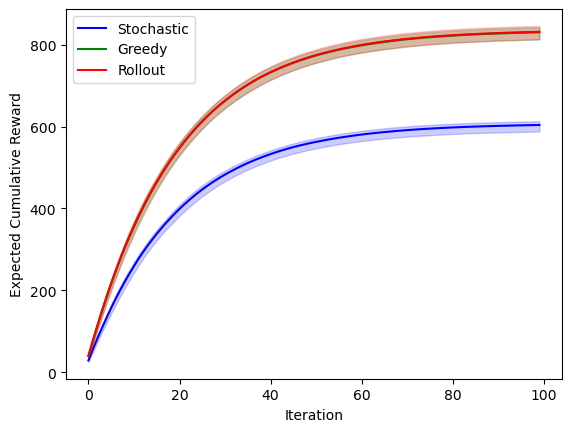}
    \end{tabular}
    \caption{The expected cumulative reward achieved by different policies, as a function of time for  $N=100$ arms identical arms.}
    \label{fig:policy_comparison-identical-reward}
\end{figure}

We consider identical arms with monotone reward structure.  Simulation results are illustrated for $N=100$  arms in Figure~\ref{fig:policy_comparison-identical-reward}. Here, we used  $M=5$ states, $A=4$ actions and $K=3$ observations. For the rollout policy, we used $L=20$ and $H=3$. The discount parameter $\beta = 0.95.$ 

Parameters used in Figure~\ref{fig:policy_comparison-identical-reward} are as follows.  For arm $n,$ $K_n = 0.6,$ and $C_n = 0.8,$ the reward function is $R_n(s,a)
= K_n a s + C_n,$   and probability matrix is same for all arms and actions. 
\[
P =
\begin{bmatrix}
0.8 & 0.2 & 0   & 0   & 0   \\
0.1 & 0.7 & 0.2 & 0   & 0   \\
0   & 0.1 & 0.7 & 0.2 & 0   \\
0   & 0   & 0.1 & 0.8 & 0.1 \\
0   & 0   & 0   & 0.2 & 0.8
\end{bmatrix}.
\]


For every arm \(n=1,\ldots,N\), the observation probability matrices are identical.
For the passive action (\(a=0\)),
\[
O_n^{(0)}=
\begin{bmatrix}
1.0 & 1.0 & 1.0 & 1.0 & 1.0\\
0.0 & 0.0 & 0.0 & 0.0 & 0.0\\
0.0 & 0.0 & 0.0 & 0.0 & 0.0
\end{bmatrix}.
\]

For action \(a=1\),

\[
O_n^{(1)}=
\begin{bmatrix}
0.4 & 0.3 & 0.2 & 0.1 & 0.1\\
0.3 & 0.5 & 0.5 & 0.7 & 0.9\\
0.3 & 0.2 & 0.3 & 0.2 & 0.0
\end{bmatrix}.
\]

For action \(a=2\),

\[
O_n^{(2)}=
\begin{bmatrix}
0.3 & 0.3 & 0.2 & 0.1 & 0.1\\
0.4 & 0.5 & 0.7 & 0.8 & 0.9\\
0.3 & 0.2 & 0.1 & 0.1 & 0.0
\end{bmatrix}.
\]

For action \(a=3\),

\[
O_n^{(3)}=
\begin{bmatrix}
0.2 & 0.1 & 0.0 & 0.0 & 0.0\\
0.5 & 0.6 & 0.8 & 0.9 & 1.0\\
0.3 & 0.3 & 0.2 & 0.1 & 0.0
\end{bmatrix}.
\]


From Figure~\ref{fig:policy_comparison-identical-reward}, we observe that the greedy policy and online rollout policy achieve higher expected cumulative reward compared to stochastic policy.

\subsection{Examples: Non-identical arms with non-identical transition probabilities but identical monotone reward structure}
We present two examples with $N = 10$ and $N = 100.$

\begin{figure}
    \centering
    \begin{tabular}{lr}
    \centering
    \includegraphics[width=0.8\linewidth]{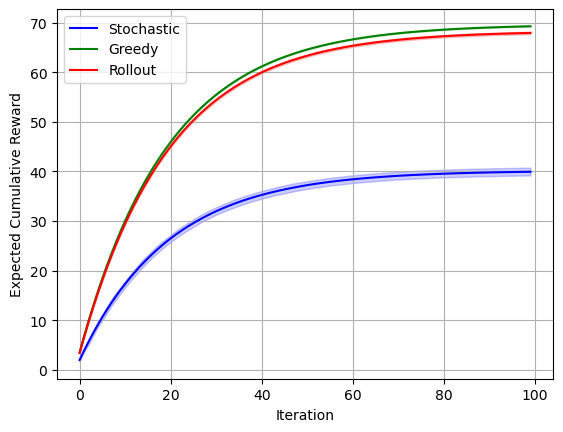}
    \end{tabular}
    \caption{The expected cumulative reward achieved by different policies as a function of time, for $N=10$ arms with non-identical transition probability matrices for all arms but identical and monotone rewards. 
    }
    \label{fig:Non-identical-Prob-10-arms6thAug26.png}
\end{figure}

Here, we have used $N=10$ arms, $M=5$ states, $A=4$ actions and $K=3$ observations. Transition probabilities for arms are different and we consider a monotone reward structure as mentioned.  Figure~\ref{fig:Non-identical-Prob-10-arms6thAug26.png}, illustrates a simulation example where we observe that the greedy policy performs the best, yielding the highest expected cumulative reward, the online rollout policy comes second and the stochastic policy performs poorly.
The performance of the greedy and online rollout policies is very close. 

\begin{figure}
    \centering
    \begin{tabular}{lr}
    \includegraphics[width=0.8\linewidth]{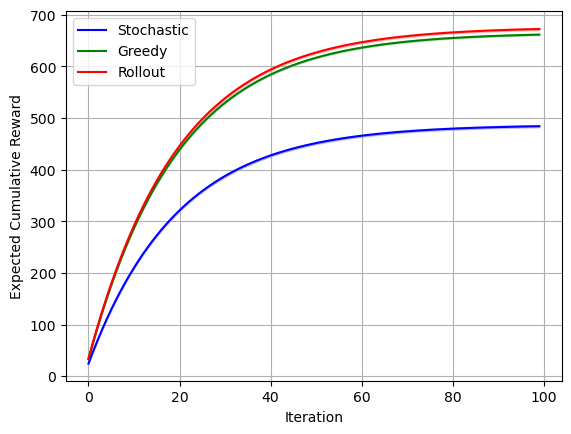}
    \end{tabular}
    \caption{The expected cumulative reward achieved by different policies as a function of time, for $N=100$ arms with non-identical transition probability matrices for all arms but identical and monotone rewards. 
    }
    \label{fig:Non-identical-Prob-100-arms9thAug26}
\end{figure}

Figure~\ref{fig:Non-identical-Prob-100-arms9thAug26}, shows the performance of the greedy and rollout policies for $N=100.$ Both theses policies perform better than the stochastic policy.

\subsection{Examples: Non-identical arms with non-identical rewards and non-monotone reward}

\begin{figure}
    \centering
    \begin{tabular}{lr}
    \hspace{-0.4cm}
    \includegraphics[width=0.8\linewidth]{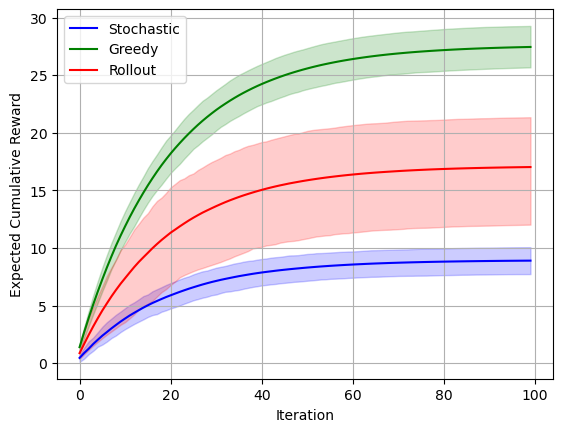}
    \end{tabular}
    \caption{The expected cumulative reward achieved by different policies as a function of time, for $N=10$ arms with non-identical and non-monotone rewards in states and actions, but, identical transition probability matrices and observation matrices for all arms. The bands around the mean curves specify the range of the $10^{\mathsf{th}}$ and $90^{\mathsf{th}}$ percentile values.}
    \label{fig:policy_comparison-10arms-non-identical-rewards}
\end{figure}

We present simulation examples for non-identical arms with non-identical reward across arms and non monotone reward structure in state and action.

Let $\bar{R}_n(s,a)$ denote the baseline reward for arm $n$. The final reward is defined as
\[
R_n(s,a)
=
\bar{R}_n(s,a)
+
(-1)^n D(s,a)
+
0.25\sin(n+1),
\]

where

\[
D=
\begin{bmatrix}
0.0 & 0.3 & -0.2 & 0.4\\
-0.4 & 0.1 & 0.5 & -0.3\\
0.2 & -0.5 & 0.1 & 0.3\\
0.5 & -0.2 & 0.4 & -0.1\\
-0.3 & 0.6 & -0.4 & 0.2
\end{bmatrix}.
\]

The factor $(-1)^n$ alternates the sign of the perturbation across arms, while the additive term
$0.25\sin(n+1)$ introduces a smooth deterministic variation in the rewards. Consequently, the resulting reward functions are heterogeneous and non-monotone across states, actions, and arms.

\begin{figure}
    \centering
    \begin{tabular}{lr}
    \includegraphics[width=0.8\linewidth]{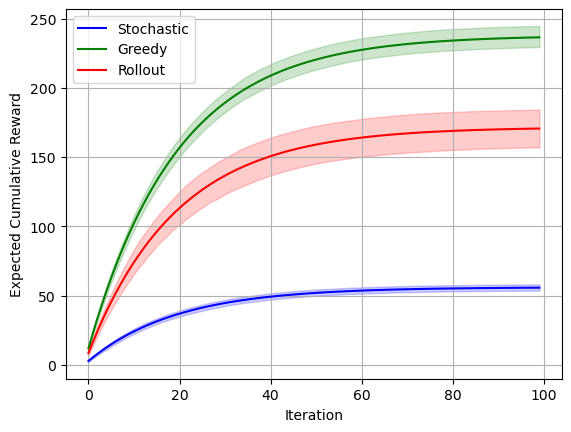}
    \end{tabular}
    \caption{The expected cumulative reward achieved by different policies, as a function of time. For $N=100$ arms. Non-identical and non-monotone rewards in states and actions but identical transition probability matrices and observation matrices for all arms. The bands around the mean curves specify the range of the $10^{\mathsf{th}}$ and $90^{\mathsf{th}}$ percentile values.}
    \label{fig:policy_comparison-100-arms-non-identical-reward}
\end{figure}

In Figures~\ref{fig:policy_comparison-10arms-non-identical-rewards} and \ref{fig:policy_comparison-100-arms-non-identical-reward}, results of simulation experiments with for $N=10$ and $N=100$ arms are shown. Other parameters are similar to earlier examples. The transition probabilities and observation probabilities are identical for all arms. 

These simulation results show that rollout policy performs poorly compared to the greedy policy with a performance gap of more than $20\%$ between the two of them. The stochastic policy performs very poorly.

\subsection{Discussion} 
We notice from the simulation results that reward structure plays an important role in determining the performance of rollout policy. Non-monotonicity of reward structure shows that performance of rollout policy is far off from the greedy policy. We further note that the greedy policy that we considered here for simulation is based on immediate reward rather than the value function based greedy policy discussed in earlier Section~\ref{sec:greedy-optimality}, where the optimality is shown.  The computation of value function for POMDP is also a challenging problem and hence the simple greedy policy without value function can be good alternative policy. Further, our numerical results illustrate that this simple policy performs better than decoupled rollout policy and stochastic policy with different reward structure.

\section{Concluding Remarks}
\label{sec:concluding-remark}
We have studied finite-state multi-action PO-RMABs. We utilized the Lagrangian relaxation method and decoupled the problem into single armed bandit problems. Then, we studied a simple one step greedy policy, and a decoupled rollout policy. We further analyzed value function of Lagrangian relaxed problem and showed that, for budget constrained multi-armed bandit problem,  monotone allocation (in action) is optimal and proved that the greedy policy is optimal for identical arms case. We demonstrated the performance of one step greedy policy, decoupled rollout policy and stochastic policy in identical arms and non-identical arms, in the simulation study. 
We observe that the one step greedy policy and rollout policy perform better than stochastic policy, for both identical and non-identical sets of arms. 

In the future, we plan to study online learning algorithms for multi-action PO-RMAB problems. 

\section{Acknowledgment}
The work of Rahul Meshram is supported from IITM NFIG Grant and SERB grant Project No EEQ/2021/000812.

\bibliographystyle{IEEEbib}

\bibliography{restless-bandits}


\end{document}